\documentclass[12pt]{article}

\usepackage{lineno}

\usepackage{fullpage}
\usepackage{amsmath}
\usepackage{amsthm}
\usepackage{amsfonts}
\usepackage{enumerate}
\usepackage{enumitem}
\usepackage{graphicx}
\usepackage{amssymb} 
\usepackage{tabularx}
\usepackage{color}
\usepackage{subfig} 
\usepackage{multirow}
\usepackage{pbox}
\usepackage{mathtools}
\usepackage{authblk}
\usepackage{psfrag}
\usepackage{lmodern,microtype}
\usepackage{booktabs}
\usepackage[T1]{fontenc}

\providecommand{\keywords}[1]{{\textit{Keywords}}: #1}

\usepackage[bookmarks,bookmarksopen,bookmarksopenlevel=2]{hyperref}

\usepackage{algorithmicx}
\usepackage{algorithm}
\usepackage{algpseudocode}

\algnewcommand{\LineComment}[1]{\State \(\triangleright\) #1}
\algnewcommand\algorithmicinput{\textbf{Input:}}
\algnewcommand\INPUT{\item[\algorithmicinput]}
\algnewcommand\algorithmicoutput{\textbf{Output:}}
\algnewcommand\OUTPUT{\item[\algorithmicoutput]}
\algnewcommand\algorithmicforeach{\textbf{for each:}}
\algnewcommand\ForEach{\item[ \algorithmicforeach]}

\theoremstyle{definition}

\newtheorem{theorem}{Theorem}
\newtheorem{lemma}[theorem]{Lemma}

\newcommand{\eps}{\epsilon}

\newcommand{\cT}{\mathcal{T}}

\newcommand{\hZ}{\hat{Z}}

\newcommand{\hK}{\hat{K}}
\newcommand{\hgain}{\widehat{gain}}
\newcommand{\hv}{\hat{v}}
\newcommand{\tK}{\tilde{K}}
\newcommand{\hT}{\hat{T}}

\newcommand{\OPT}{\mathtt{OPT}}
\newcommand{\opt}{\mathtt{opt}}
\newcommand{\mj}{\mathtt{jobs}}

\newcommand{\K}[1]{}
\renewcommand{\K}[1]{{\textbf{\color{blue} [@@K:{#1}] \newline}}}

\newcommand{\G}[1]{}
\renewcommand{\G}[1]{{\textbf{\color{red} [@@G:{#1}] \newline}}}

\title{On Throughput with a Span Budget}

\date{\today}
\author{Adrian Calinescu\thanks{ {\tt adriancyay@gmail.com}.}
and
Gruia C\u alinescu\thanks{The Research Institute of the University of Bucharest. {\tt gcali9999@gmail.com} } }
\begin{document}
\maketitle
\begin{abstract}
We consider two variants of the following
scheduling maximization problem.
The input consists of a set $J$ of jobs and a budget $K$.
Each job $j \in J$ is defined by its release time $
r_j \in \mathbb{N}$, deadline $d_j \in \mathbb{N}_{\ne 0}$,
 processing time $p_j \in \mathbb{N}_{\ne 0}$,
 and a weight (which we call {\em gain}) $g_j$.
We have access to one machine that can process an unlimited
number of jobs in parallel,
but it can only be turned on for at most $K$ units of time
(the so-called {\em span},  or {\em active time}, or 
{\em busy time} is bounded by $K$).
The objective is to select at most $K$ units of time
to maximize the total gain of the jobs that can be scheduled
during the selected time slots, the so-called {\em throughput}.

In the first variant, 
the jobs must be scheduled without preemption. 
We observe that this problem is NP-hard 
obtain pseudopolynomial algorithms and a 
fully polynomial-time approximation scheme (FPTAS).

In the second variant, preemption is allowed for free at integer
time slot boundaries. Previous results consist of
a Strong NP-hardness proof and an $\Omega(1/\log K)$
 approximation algorithm. We provide APX-hardness and
a constant-factor approximation algorithm with running time polynomial in $nK$.
\end{abstract}



\section{Introduction}
Scheduling with parallelism is a fundamental problem
 in computer science. 
One scenario  is parallelism over memory.
In terms of energy saving, 
memory can be turned off when it is not accessed \cite{amur2010robust,calinescu2018energy}.
At each time slot when the memory is on (active),
the scheduler can work on a group jobs.
Meanwhile, the memory bank consumes a fixed amount of energy during this active time slot, regardless of the number of jobs that access the memory.
In another scenario, one can rent computation time in the cloud,
and wants to this as efficiently as possible.

In this paper, we assume unbounded parallelism,
so that one machine, when on, has the capacity to
run all the input jobs in parallel.
The input consists of a set $J$ of jobs and a budget $K$.
Each job $j \in J$ is defined by its release time $
r_j \in \mathbb{N}$, deadline $d_j \in \mathbb{N}_{\ne 0}$,
 processing time $p_j \in \mathbb{N}_{\ne 0}$,
 and a weight (which we call {\em gain}) $g_j$.

In this paper, the machine
can only be turned on for at most $K$ units of time
(the so-called {\em span},  or {\em active time}, or 
{\em busy time} is bounded by $K$).
The objective is to select at most $K$ units of time
to maximize the total gain of the jobs that can be scheduled
during the selected time slots, the so-called {\em throughput}.

With  jobs that can be preempted at integral units of time,
this problem was introduced by Albers and van der Heijden 
\cite{AvH26}. They  present 
a Strong NP-hardness proof (which rules out a FPTAS)
 and an $\Omega(1/\log K)$
 approximation algorithm with running time polynomial in $nK$. 

Somewhat related to our problem is the Highway Problem
for which Grandoni and Rothvoss provide a PTAS \cite{GR16},
improving on previous work \cite{GS10,BB07}.
In the Highway problem, we are given an path graph 
(the highway), and a set of
paths (the drivers), each one with its own budget.
 For a given assignment of edge weights (the tolls), the
highway owner collects from each driver the weight
of the associated path, when it does not exceed the
budget of the driver, and zero otherwise.
The goal is choosing weights so as to maximize the profit.

The preemptive variant however does not admit a PTAS unless
P=NP, as APX-hardness is proved in Appendix \ref{s_apx},
using a reduction that borrows heavily from \cite{AvH26}.
As $K$ in our proof is polynomial in $n$,
this rules out a PTAS with running time polynomial in $nK$.

Based on ideas from \cite{GR16}, we obtain a constant-fact
approximation for the preemptive variant. We do not
attempt to optimize this constant. The running time of our
approximation algorithm is polynomial in $nK$.

We also study the non-preemptive variant of the paper.
Here we observe NP-hardness, and show how the 
dynamic programs of Khandekar et al. \cite{KSST15} 
(we discuss this paper in the next subsection)
can be easily
adapted to obtain pseudopolynomial algorithms and a 
fully polynomial-time approximation scheme (FPTAS).

\subsection{Related Work}

Armbruster et al.  \cite{AGTW26} studies
throughput when the  machine of capacity 1, and jobs are 
not preemptive. They obtain a $(3/4)$-approximation 
(or $4/5$ if ),
improving \cite{ILM20} and \cite{COR06}.

In the same category of problems is the minimization
of span, active time, or busy time, when all the jobs must
be scheduled.
In the model with unlimited parallelism that our paper studies,
span equals busy time equals active time.

 Precisely, Span Minimization asks for a schedule on the machine in which the time horizon is discretized into time slots of unit length, where time slot $t$ is the interval $[t-1,t)$ with $t \in \mathbb{N}_{\ne 0}$\footnote{The half-open convention keeps adjacent time slots disjoint.}, and time slot $t$ is called {\em active} if the machine is on during $[t-1,t)$.
Job $j$ is characterized by release time
$r_j$, processing time $p_j$, and deadline $d_j$.
The interval $[r_j,d_j)$ is also called the {\em window} $W_j$ of job $j$.
Every job is feasible: $0<p_j\le d_j-r_j$.
Jobs are flexible in the sense that the size of the window of a job can be much larger than its processing time.
In the nonpreemptive busy-time minimization problem, the algorithm must decide for each
job $j$  an interval $I_j$ of length  $p_j$ contained in $W_j$ during which job $j$ is
to be processed by the machine. 
The objective is to minimize the
so-called {\em busy machine time},
which is the  total length of $\bigcup_j I_j$,
also called {\em span} in the literature.
Formally, for a measurable set of real numbers $V$, we use
$\lambda(V)$ to denote the Lebesgue measure of $V$,
and the objective is to minimize
$\lambda \left( \bigcup_j I_j \right)$.

The non-preemptive Span Minimization 
has a dynamic-programming-based polynomial-time exact algorithm \cite{KSST15}
(the paper also considers machines of bounded capacity).
Baptiste~\cite{baptiste2006scheduling} was the first to use
sophisticated dynamic programs for similar scheduling problems,
with ideas that carry over to this paper.
Span Minimization also has online algorithms 
\cite{ren2017online}, \cite{koehler2017busy}, and
\cite{CCW26a},  which would give faster approximation algorithms.
The preemptive version of Span Minimization has
a simple greedy exact algorithm  \cite{CKM17}.

With capacities on the machine, we have the Active Time and
Busy Time problems (in the Active Time, only one machine
is available at any given time, while in Busy Time,
an unlimited number of machines are available but one must
pay for each of them for the duration it is used). See
 \cite{ChangGK14,CKM17,kumar2018brief,CL19,CW21,CaoFLMRU22,saha2021npcompletenessactivetimescheduling} 
and the references cited there for this  line of work.


\section{Formulation}\label{sec-form}
The input consists of a set $J$ of jobs and a span budget $K\in\mathbb{N}$.
Each job $j \in J$ is defined by its release time $r_j \in \mathbb{N}$, deadline $d_j \in \mathbb{N}_{\ne 0}$, processing time $p_j \in \mathbb{N}_{\ne 0}$, and gain $g_j\in\mathbb{N}_{\ne 0}$.
We consider a schedule on a single machine in which the time horizon is discretized into time slots of unit length. Time slot $t$ is the interval $[t-1,t)$ with $t\in\mathbb{N}_{\ne 0}$, and it is called {\em active} if the machine is on during $[t-1,t)$.
The machine has unlimited parallelism: any number of jobs may execute
in a time slot, while each job receives at most one unit of processing
in that slot.
We assume all the values in the input are integers.
In the preemptive variant, jobs can be interrupted during execution and resumed later; preemption is allowed only at integer time points, i.e., at time slot boundaries.
In the nonpreemptive variant, each selected job executes in one interval.

The objective is to select a subset $S\subseteq J$ of maximum total gain
$g(S)$ that can be completed using at most $K$ active time slots.

Without loss of generality, we assume the smallest job release time is $0$ and the largest job deadline is $T$, and write $\mathcal{T} = \{1,2,\ldots,T\}$ for the set of time slot indices.
%
Also, we denote the time interval $[r_j,d_j)$ as job $j$'s window
$W_j$.
We use the phrase {\em open a time slot} to mean turning on the machine during that time slot. For an interval $I$, we denote by
$L(I)$ and $R(I)$ its left and right  endpoint respectively.
Thus $\lambda(I) =  R(I) - L(I)$.

Translate time so that $\min_{j\in J}r_j=0$, put
$T=\max_{j\in J}d_j$, and write $p_{\max}=\max_{j\in J}p_j$.
We make these choices to 
match the horizon notation $[0,T)$ of \cite{KSST15}.
$\OPT$ is the set of jobs in an optimum solution
for the instance at hand, and $\opt = g(\OPT)$.

A {\em timeslot} is an interval $[t,t+1)$.
We say that a set of timeslots $F$ covers  a job $j$ if
$\lambda (N \cap W_j) \geq p_j$. With this definition,
the preemptive variant of TSB becomes: find $K$ timeslots
to maximize the total gain of covered jobs.

We discard all jobs with nonpositive gains. We also discard jobs
 $j$
 with $p_j > K$ or with $p_j > \lambda(W_j) = d_j - r_j$.
For the remaining set $J$, let $n=|J| \geq 1$, define
$g(S)=\sum_{j\in S}g_j$ for $S\subseteq J$, and let
$G=g(J)$ be the total gain, an upper bound on the throughput.

\section{Nonpreemptive jobs}
\label{s_nonp}

If all the jobs are rigid and their windows are disjoint,
we have an instance of the NP-hard problem Knapsack.
Thus maximizing throughput is also NP-hard.
Knapsack admits pseudopolynomial-time algorithms and
fully polynomial-time approximation schemes, and
it is rather easy (below) to adapt the dynamic program 
of Khandekar et al.  \cite{KSST15} to obtain the same results for
Throughput with Span Budget. We follow \cite{KSST15} closely,
also fixing one minor bug which we communicated to
the authors in 2024.

We say that job $h$ fits in interval $I$ 
if $\lambda\bigl(I\cap W_h\bigr)\ge p_h$.

\subsection{Interesting times}

Let $s_j =  d_j - p_j$, the starting deadline of job $j$.
Let $f_j =  r_j + p_j$, the earliest time when job
$j$ can finish.

\begin{lemma} [Lemma 3.3 of \cite{KSST15} with our notation]
Let $S$ be a set of jobs.
W.l.o.g., we may assume that the busy period of
any machine in a schedule of all of $S$ starts at a time given
by $s_h$ for some job $h \in S$ and ends at a time given by
either $r_j +p_j$,  for $j \in S$
or by $s_h + p_i$, for $i\in S$ (where $h=i$ is possible).
Furthermore, we can assume that
the start time of any job $j$ is either its release time $r_j$
or the start time of the busy period of some machine.
\label{l_canon}
\end{lemma}

In fact, \cite{KSST15} only states this
for a schedule that has minimum span.
But it holds for any schedule, since if it is not
of minimum span, we can first replace it by 
a schedule of minimum span,
 and then apply Lemma 3.3 of \cite{KSST15}.

Let $\cT_s$ be the ``set of interesting job starting times'',
 $\{s_j, r_j \mid j \in J\}$, and $\cT_f$ be the
``set of interesting interval finishing times'',
$\{r_j+p_i,s_j+p_i\mid i,j\in J\}$.
There is a difference here from Definition 3.1 of \cite{KSST15}
as we fix a bug in their dynamic program by separating
the set of interesting times into two sets.
Note that $|\cT_s| \leq 2 n $ and $|\cT_f| \leq 2 n^2$.

The following is Definition 3.2 of \cite{KSST15}, with
the same minor correction, and our notation.
For $a \in \cT_f \cup \{0\}$, $b \in \cT_s \cup \{T\}$
 with $a<b$, and
$\ell \in \{p_j\mid j\in J\}$, define the set of jobs
\begin{equation}
 \mj(a,b,\ell)=\{j\in J\mid p_j\leq\ell,\ f_j>a,\ s_j<b\}.
\label{e_jobs}
\end{equation}

The two strict inequalities in (\ref{e_jobs})
imply that every feasible execution of a job $j\in\mj(a,b,\ell)$
must intersect $[a,b)$, but $j$ might not fit in $[a,b)$.
To simplify further notation, define
 $\mj(a,b,\ell)=\emptyset$ if $a\geq b$.

\subsection{A Pseudopolynomial-Time Algorithm (polynomial in $K$)}

For $t_1 \in \cT_f \cup \{0\}$ and $t_2 \in \cT_s \cup \{T\}$ with
 $0\leq t_1<t_2\leq T$, $\ell$ equal
to an input processing time, and an integer $k\in\{0,1,\ldots,K\}$, let
\[
 W([t_1,t_2),\ell,k)
\]
be the maximum total gain of a subset $S\subseteq
\mj(t_1,t_2,\ell)$ with feasible executions starting at integer
times $\sigma_j \in \cT_s$ and satisfying
\begin{equation}\label{eq:local_span_constraint}
 \lambda \left( [t_1,t_2)\cap
 \bigcup_{j\in S}[\sigma_j,\sigma_j+p_j) \right)\leq k.
\end{equation}
We use this instead of the $\mathtt{cost}([t_1,t_2),\ell)$
of \cite{KSST15}
as we are interested in maximizing throughput, not minimizing span.
The idea (both in \cite{KSST15} and here)
is that the time outside of the interval $[t_1,t_2)$
does not count in the budget, or you may think of this time outside
$[t_1,t_2)$ as being free.

To simplify boundary cases,
set  $W([t_1,t_2),\ell,k)=0$ when $t_2\le t_1$ or $k \leq 0$.

Lemma \ref{l_canon} implies:
\begin{equation}\label{eq:root-with-given-budget}
 W([0,T),p_{\max},K)=\opt.
\end{equation}

\paragraph{Recurrence relation}

Lemma~3.4 of \cite{KSST15} fixes a longest
job of $\mj(t_1,t_2,\ell)$ and guesses its placement.
Here, guess instead a longest 
job $j\in\mj(t_1,t_2,\ell)$ 
in an optimum solution to this subproblem
and guess its placement. Choose
$t\in\cT_s\cap[r_j,s_j]$ and place $j$ in $[t,t+p_j)$.
Note that $t + p_j \in \cT_f$.
In fact, we do not know $j$ and its placement, so the
dynamic program will try all the possibilities.
Define 
\begin{equation}\label{eq:jobs_dissapear}
F(j,t) =
  \mj(t_1,t_2,p_j) \setminus 
  \bigl(\mj(t_1,t,p_j)\cup\mj(t+p_j,t_2,p_j)\bigr).
\end{equation}
Using the bound on their processing times, we obtain that
all the jobs of $F(j,t)$ can be scheduled with starting
times in $\cT_s$ so that
the part of their execution inside  $[t_1,t_2)$
is inside the interval $[t,t+p_j)$.
Also,  note that $j\in F(j,t)$.
Moreover, the sets $\mj(t_1,t,p_j)$ and $\mj(t+p_j,t_2,p_j)$
are disjoint, and if both are not empty,
a job in $\mj(t_1,t,p_j)$ cannot be scheduled in 
an interval that has nonempty intersection with $[t+p_j, t_2)$
and a job in $\mj(t + p_j,t_2,p_j)$ cannot be scheduled in 
an interval that has nonempty intersection with $[t_1, t)$.
Also note that the number of timeslots used by job $j$ inside 
$[t_1,t_2)$ is
 $c(j,t) := \min(p_j, t + p_j - t_1, t_2 - t, t_2-t_1)$.

These observations allow us to write the recurrence relation:
\begin{equation}
\label{eq:recurrence-given-budget}
\begin{split}
W([t_1,t_2),\ell,k)
={}&\max_{\substack{j\in\mj(t_1,t_2,\ell)\\
 t\in\cT_s\cap[r_j,s_j]\\
 c(j,t) \leq k \\
 k_L\in\{0,1,\ldots,k-c(j,t)\}}}
 \Bigl(g(F(j,t))+W([t_1,t),p_j,k_L)\\
 &\hspace{15mm}+W([t+p_j,t_2),p_j,k-k_L- c(j,t) )\Bigr),
\end{split}
\end{equation}
where we make the convention that the maximum taken over an
empty set is $0$.

A dynamic program follows. 
To compute $g(F(j,t))$ in constant time, we
precompute all the $O(n^4)$ quantities
$g(\mj(a,b,q))$ in $O(n)$ each (total: $O(n^5)$), and
then use that $\mj(t_1,t_2,p_j)$ is the disjoint
union of $F(j,t)$, $\mj(t_1,t,p_j)$, and $\mj(t+p_j,t_2,p_j)$.

 There are
 $O(n \cdot n^2 \cdot n \cdot K)$ quantities to be computed,
and each computation involves trying at most $n\cdot 2n\cdot K$
possibilities, and each possibility takes constant time
to compute, for a total running time of $O(n^6 K^2)$.

\subsection{A Pseudopolynomial-Time Algorithm (polynomial in $G$)}

Recall that $G=g(J)$.
For $t_1 \in \cT_f \cup \{0\}$ and $t_2 \in \cT_s \cup \{T\}$ with
 $0\leq t_1<t_2\leq T$, $\ell$ equal
to an input processing time, 
and an integer $g \in\{0,1,\ldots,G\}$, let
\[
 G([t_1,t_2),\ell,e)
\]
be the minimum span inside $[t_1,t_2)$
 of a subset $S\subseteq
\mj(t_1,t_2,\ell)$
 with feasible executions starting at integer
times $\sigma_j \in \cT_s$ and satisfying $g(S) \geq e$.

To be precise, the span inside $[t_1,t_2)$ 
of $S$ 
 with feasible executions starting at integer
times $\sigma_j$  is:
\begin{equation}\label{eq:local-span_objective}
 \lambda \left( [t_1,t_2)\cap
 \bigcup_{j\in S}[\sigma_j,\sigma_j+p_j) \right).
\end{equation}

To simplify boundary cases, for $e > 0$,
set  $G([t_1,t_2),\ell,g)=\infty$ when $t_2\le t_1$ or $t_1 < t_2$
and $g(\mj(t_1,t_2,\ell)) < g$. If $e = 0$, set
$G([t_1,t_2),\ell,g)=0$.

Lemma \ref{l_canon} implies:
\begin{equation}\label{eq:root_}
 \opt = \max\{ e \; | \; G([0,T),p_{\max},e) \leq K\}.
\end{equation}

\paragraph{Recurrence relation}
Guess a longest job $j\in\mj(t_1,t_2,\ell)$ 
in an optimum solution to the $G([t_1,t_2),\ell,e)$
subproblem and guess $j's$ placement. Choose
$t\in\cT_s\cap[r_j,s_j]$ and place $j$ in $[t,t+p_j)$.
Note that $t + p_j \in \cT_f$.
In fact, we do not know $j$ and its placement, so the
dynamic program will try all the possibilities.
Define 
\begin{equation}
F(j,t) =
  \mj(t_1,t_2,p_j) \setminus 
  \bigl(\mj(t_1,t,p_j)\cup\mj(t+p_j,t_2,p_j)\bigr).
\end{equation}
Using the bound on their processing times, we obtain that
all the jobs of $F(j,t)$ can be scheduled with starting
times in $\cT_s$ so that
the part of their execution inside  $[t_1,t_2)$
is inside the interval $[t,t+p_j)$.
Also,  note that $j\in F(j,t)$.
Moreover, the sets $\mj(t_1,t,p_j)$ and $\mj(t+p_j,t_2,p_j)$
are disjoint, and if both are not empty,
a job in $\mj(t_1,t,p_j)$ cannot be scheduled in 
an interval that has nonempty intersection with $[t+p_j, t_2)$
and a job in $\mj(t + p_j,t_2,p_j)$ cannot be scheduled in 
an interval that has nonempty intersection with $[t_1, t)$.
Also note that the number of timeslots used by job $j$ inside 
$[t_1,t_2)$ is
 $c(j,t) := \min(p_j, t + p_j - t_1, t_2 - t, t_2-t_1)$.
Define $R(j,t,e) = \min (e, g(F(j,t)))$. so that we do
not have negative numbers in the recurrence.

These observations allow us to write the recurrence relation:
\begin{equation}
\label{eq:recurrence-budget}
\begin{split}
G([t_1,t_2),\ell,e)
={}&\min_{\substack{j\in\mj(t_1,t_2,\ell)\\
 t\in\cT_s\cap[r_j,s_j]\\
 e_L\in\{0,1,\ldots,e-R(j,t,e) \}}}
 \Bigl(c(j,t)+ G([t_1,t),p_j,e_L)\\
 &\hspace{15mm}+G([t+p_j,t_2),p_j,g-e_L- R(j,t,e) ) \Bigr),
\end{split}
\end{equation}
where we make the convention that the minimum taken over an
empty set is $\infty$.

A dynamic program follows. 
To compute $g(F(j,t))$ in constant time, we
precompute all the $O(n^4)$ quantities
$g(\mj(a,b,q))$ in $O(n)$ each (total: $O(n^5)$), and
then use that $\mj(t_1,t_2,p_j)$ is the disjoint
union of $F(j,t)$, $\mj(t_1,t,p_j)$, and $\mj(t+p_j,t_2,p_j)$.

 There are
 $O(n \cdot n^2 \cdot n \cdot G)$ quantities to be computed,
and each computation involves trying at most $n\cdot 2n\cdot G$
possibilities, and each possibility takes constant time
to compute, for a total running time of $O(n^6 G^2)$.

\subsection{FPTAS}
This is an immediate adaptation of the FPTAS for Knapsack, 
obtained as in \cite{Vazirani_book,IbarraK75}
from its pseudopolynomial-time algorithm (polynomial in $G$).
Let $g_{\max}$ be the largest gain of any job.

Given $\eps > 0$, let $Q = \frac{\eps g_{\max}}{n}$.
Define $g'_j = \lfloor g_j / Q \rfloor$
and use the dynamic program from the previous section
to find a set $S' \subset J$ of maximum gain that
can be scheduled in $K$ timeslots. Output $S'$.

We have $G' \leq n g'_{\max} = n^2/\eps$.
The approximation ratio computation
is exactly as in Lemma 8.3 of \cite{Vazirani_book}.
We obtain a $(1-\eps)$-approximation in time 
$O \left( n^6  (n^2/\eps)^2 \right)$. 

\section{Preemptive Jobs}

Our constant-ratio approximation algorithm proceeds as follows:

\begin{enumerate}
	\item Identify a set of $2nK$  timeslots such that
	we can assume that any optimums solution
	 only uses this timeslots. This is achieved by  Lemma 1
	of the arxiv version of \cite{AvH26}.
	\item Separate the {\em long} jobs, those with processing
	time strictly larger than $K/2$, from the {\em short} jobs.
	\item Use Lemma 4 of \cite{AvH26} and the discussion
	that follows to find an exact solution for long jobs.
	\item Use our algorithm to find a constant approximation
	for short jobs.
	\item return the best of the two solutions.
\end{enumerate}

It will be straightforward to implements all these
algorithm to work in time polynomial in $nK$,
which is also the case for \cite{AvH26}.
Our constant-ratio algorithm for short jobs proceeds in stages:

\begin{enumerate}
	\item Find a set of jobs $Y$ and a set $Z$ of at most
	 $K$ timeslots so that $g(Y) \geq (1/16) \opt$ and 
	for each  job $j \in Y$, at least $p(j)/3$ timeslots of 
	$Z$ are in $W_j$ (the window of $j$).
	This ``bicriteria approximation"
  	is the most involved part of this paper, and tackled in the
	 next subsection.
	\item  Find a set of timeslots $\hZ$ with $|\hZ| \leq 5 |Z|$
	so that every job of $Y$ can be  scheduled in $\hZ$.
	  This is done by ``expanding" every timeslot of 
	$Z$ twice in each direction,
	with full description in Subsection \ref{ss_expand}
	\item Find a set of timeslots $Z' \subseteq \hZ$ with
	$|Z'| \leq K$ so that the set $Y'$ of jobs of $Y$ that
	can be scheduled in $Z'$ has $g(Y') \geq (1/10) g(Y)$.
	This is achieved by a ``sliding window" method
	with full description in Subsection \ref{ss_sliding}.
	\item the output of this algorithm consists of $(Y',Z')$.
\end{enumerate}

The ratio is improved since all the short jobs are considered 
together, instead of further bucketing as in \cite{AvH26}.

\subsection{The bicriteria approximation for short jobs}
\label{ss_bicr}

Let us describe first an auxiliary problem, inspired by
Grandoni and Rothvoss
\cite{GR16}. In addition, we employ a 
two-dimensional shifting argument from \cite{GR16} that
can be traced to Arora \cite{A98}.

\begin{figure}[H]
\psfrag{v}{{\tiny{$v$}}}
\psfrag{v1}{{\tiny{$v_1$}}}
\psfrag{v2}{{\tiny{$v_2$}}}
\psfrag{v3}{{\tiny{$v_3$}}}
\psfrag{v4}{{\tiny{$v_4$}}}
\psfrag{x5}{{\tiny{$u_1$}}}
\psfrag{x6}{{\tiny{$u_2$}}}
\psfrag{x7}{{\tiny{$u_3$}}}
\psfrag{x8}{{\tiny{$u_4$}}}
\psfrag{y5}{{\tiny{$w_1$}}}
\psfrag{y6}{{\tiny{$w_2$}}}
\psfrag{y7}{{\tiny{$w_3$}}}
\psfrag{y8}{{\tiny{$w_4$}}}
\psfrag{x1}{{\tiny{$x_1$}}}
\psfrag{x2}{{\tiny{$x_2$}}}
\psfrag{x3}{{\tiny{$x_3$}}}
\psfrag{x4}{{\tiny{$x_4$}}}
\psfrag{y1}{{\tiny{$y_1$}}}
\psfrag{y2}{{\tiny{$y_2$}}}
\psfrag{y3}{{\tiny{$y_3$}}}
\psfrag{y4}{{\tiny{$y_4$}}}
  \centering
    \includegraphics[width = 0.99\textwidth]{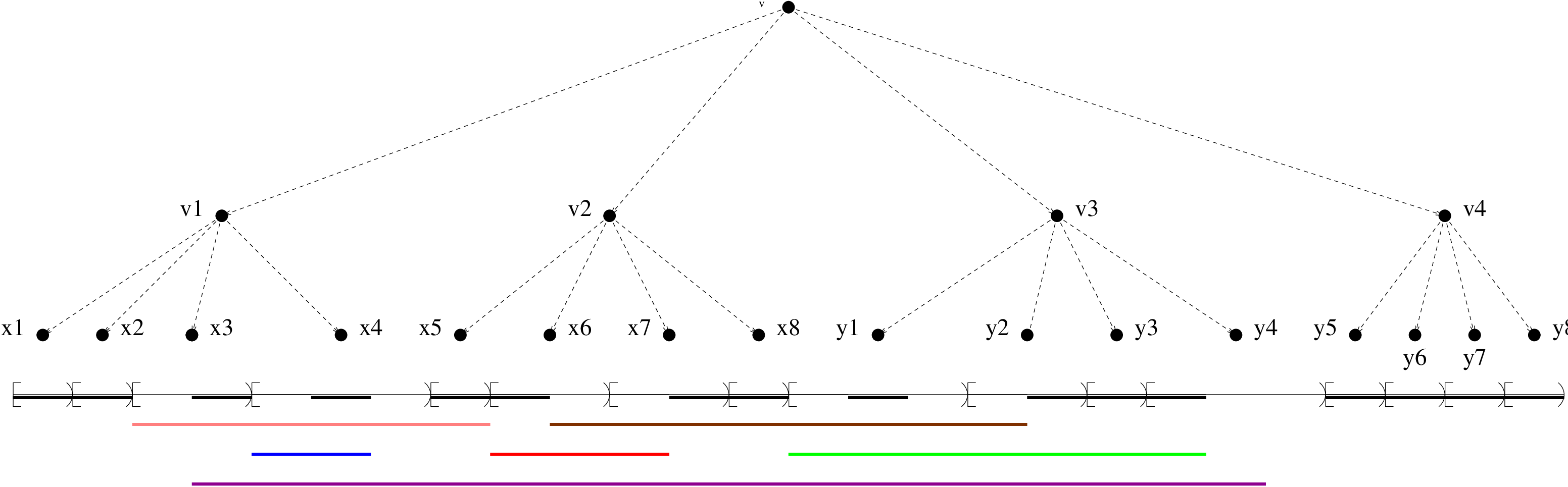}
    \caption{
	An A-quad. The timeslots associated with leafs are
	marked as solid thick black unit-length segments.
	The intervals associated with the leafs are closed
	on the left and open on the right. The intervals
	associated with an internal node are the union of the
	four intervals associated with the four children of the
	internal node.  The rank of $v$ is 2, $v_1$ has rank 1,
	and $x_2$ has rank 0.
	The windows of six jobs are represented
	by thick lines with colors.
	In terms of covered and hemi-covered jobs,
	the situation is as follows. 
	The blue job has processing time $1$ and is covered and
	 hemi-covered by the leaf node $x_4$. 
	The red job has processing time $2$, is not covered,
	 and is hemi-covered by the internal node $v_2$
	 and its second child $u_2$. 
	The green job has processing time $4$ and is covered,
	but not hemi-covered ($v_3$ is the only node
	that might cover this job, but its second child $y_2$
	only contributes 1, less than the $4/3$ required).
	The purple job has processing time $4$ and is covered,
	 and is hemi-covered by the internal node $v$
	 and its second child $v_2$. 
	The brown job has processing time $4$ and is neither
	covered nor hemi-covered, as its window is contained
	in the interval $I(v)$, but does not contain $I(v_2)$.
	For the same reason the pink job is not hemi-covered,
	even though it has processing time $1$.
    }
    \label{f_quad_A}
\end{figure}

\begin{figure}[H]
\psfrag{v}{{\tiny{$v$}}}
\psfrag{v1}{{\tiny{$v_1$}}}
\psfrag{v2}{{\tiny{$v_2$}}}
\psfrag{v3}{{\tiny{$v_3$}}}
\psfrag{v4}{{\tiny{$v_4$}}}
\psfrag{x5}{{\tiny{$u_1$}}}
\psfrag{x6}{{\tiny{$u_2$}}}
\psfrag{x7}{{\tiny{$u_3$}}}
\psfrag{x8}{{\tiny{$u_4$}}}
\psfrag{y5}{{\tiny{$w_1$}}}
\psfrag{y6}{{\tiny{$w_2$}}}
\psfrag{y7}{{\tiny{$w_3$}}}
\psfrag{y8}{{\tiny{$w_4$}}}
\psfrag{x1}{{\tiny{$x_1$}}}
\psfrag{x2}{{\tiny{$x_2$}}}
\psfrag{x3}{{\tiny{$x_3$}}}
\psfrag{x4}{{\tiny{$x_4$}}}
\psfrag{y1}{{\tiny{$y_1$}}}
\psfrag{y2}{{\tiny{$y_2$}}}
\psfrag{y3}{{\tiny{$y_3$}}}
\psfrag{y4}{{\tiny{$y_4$}}}
  \centering
    \includegraphics[width = 0.99\textwidth]{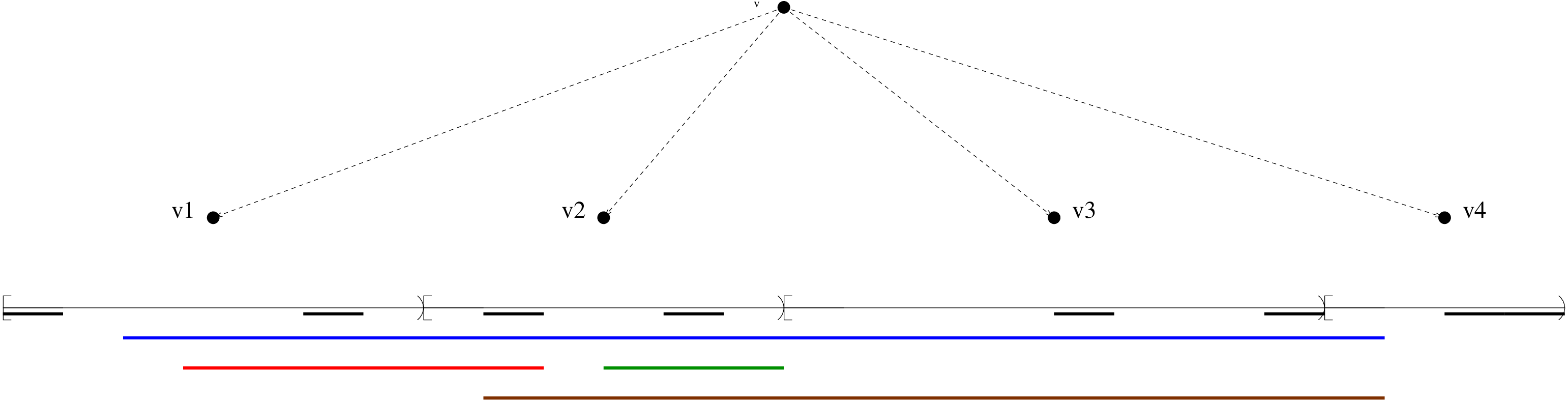}
    \caption{
	A B-quad. The timeslots associated with leafs are
	marked as solid thick black unit-length segments.
	The intervals associated with the leafs are closed
	on the left and open on the right. The intervals
	associated with an internal node are the union of the
	four intervals associated with the four children of the
	internal node.  The rank of $v$ is 1, 
	and its children $v_1$, $v_2$, $v_3$, and $v_4$ each
	have rank 0.
	The windows of four jobs are represented
	by thick lines with colors.
	In terms of covered and hemi-covered jobs,
	the situation is as follows. 
	The blue job has processing time $5$ and is covered
	 and is hemi-covered by the internal node $v$
	 and its second child $v_2$. 
	The red job has processing time $3$ and is neither
	covered nor hemi-covered, as its window is contained
	in the interval $I(v)$, but does not contain $I(v_2)$.
	The green job has processing time $3$ and is not covered,
	but is hemi-covered by the leaf node $v_2$.
	The brown job has processing time $1$ is covered but
	not hemi-covered, as its window is contained
	in the interval $I(v)$, but does not contain $I(v_2)$.
    }
    \label{f_quad_B}
\end{figure}

For us, a {\em quad-tree} $E$ has that every internal
node has four
children, and all the leaves are on the same level. 
Each node $v$ of a quad-tree has an associated interval $I(v)$
from the time axis, and a rank $l$.
Unless $v$ is a leaf, the rank of its four children 
$v_1, v_2, v_3, v_4$ is $l-1$, and the associated interval
$I(v)$ is the
disjoint union of the intervals $I(v_1), I(v_2), I(v_3), I(v_4)$,
where these four intervals appear on the time axis in the
order above (so $L(I(v)) = L(I(v_1))$, $R(I(v_1)) = L(I(v_2))$,
$R(I(v_2)) = L(I(v_3))$,
$R(I(v_3)) = L(I(v_4))$, and
$R(I(v_4)) = R(I(v))$.  The rank of leaves is $0$.
The interval associated with the
root of the quad-tree is the whole timeline.
We have two types of quad-trees:
 type $A$ has for each leaf $v$ one timeslot open in $I(v)$,
 and type $B$ which
 has for each leaf $v$ two timeslots open in $I(v)$.
We call these trees {\em A-quads} and {\em B-quads} respectively.
See Figure \ref{f_quad_A} for an example of a A-quad, and 
Figure \ref{f_quad_B} for an example of a B-quad.
Node that, in a A-quad, for a node $v$ of
rank $l$, there are exactly $4^l$ open slots in $I(v)$.
In a B-quad, for a node $v$ of
rank $l$, there are exactly $2 \cdot 4^l$ open slots in $I(v)$.
Note that the open timeslots mentioned above
are considered part of the quad-tree, and are associated with
the  corresponding leafs of the quad-tree.

Assume that $K' = 4^L$ for positive integer $L$,
 and let $[0,T']$ be the time axis. 
Inspired by Section ... of \cite{GR16},  we define the
$A$-Hemi-$K'$-Throughput problem, or AHKT.

The input for AHKT consists of numbers $T'$, 
and $K'$,  where $K'$ must be a power of $4$, a set $M$ of
{\em mandatory} timeslots, and a set of jobs $J'$, where,
as in the original problem, each job $j \in J'$
 is defined by its release time $r_j \in \mathbb{N}$, deadline $d_j \in \mathbb{N}_{\ne 0}$, processing time $p_j \in \mathbb{N}_{\ne 0}$, and gain $g_j\in\mathbb{N}_{\ne 0}$.

A feasible solution of the AHKT problem
is one A-quad $A$ where the root has level $L = \log_4 K'$
and each mandatory timeslot is associated with some leaf of $A$
(thus $M \leq K'$ is needed for feasibility).
The objective is to maximize the total gain of 
the jobs {\em hemi-covered} by $A$. See Figures \ref{f_quad_A} 
for an example illustrating this definition. To find out if a
job $j$ is hemi-covered by a A-quad $A$, first find the
node $v$ of $A$ such that the window of job $j$, $W_j$, is
included in $I(v)$, but $W_j \not \subseteq I(v_i)$,
for any of the four  children $v_i$ of $v$.
If $v$ is a leaf of $A$, and the open timeslot inside  $I(v)$
(the open timeslot associated to $v$)
is inside $W_j$ and $p_j \leq 3$,
 then $j$ is hemi-covered by $A$.
If $v$ is not a leaf, has level $l>0$, and has children
$v_1, v_2, v_3, v_4$, and $I(v_2) \subseteq W_j$, and 
$p_j \leq 3 \cdot 4^{l-1}$,  then  $j$ is hemi-covered by $T'$

Despite the name,
we can have that a job $j$ is covered by the  timeslots
associated with A-quad $A$ while $j$ is not hemi-covered,
as is the red job in Figure \ref{f_quad_A}.

Assume that $\hK = 2 \cdot  4^L$ for positive integer $L$,
 and let $[0,\hT]$ be the time axis. 
Similar to AHKT, we define the
$B$-Weakly-$\hK$-Throughput problem, or BHKT,
where we seek to maximize the total gain of jobs
hemi-covered by a B-quad tree B 
(so a leaf of $B$ has two associated open timeslots).
See Figure \ref{f_quad_B} for an example.

Both AHKT and BHKT can be solved exactly in time polynomial
in $n$ and $T'$ (or $\hT$) by a  dynamic program. We only
describe this program for BHKT (AHKT being slightly simpler).
The idea comes from the (D) part of Algorithm 1 of 
\cite{GR16}. 
For any $l \geq 0$ and $I$, we compute
$\hgain(I,l)$ as the maximum total gain of jobs hemi-covered 
by a B-quad where the root $\hv$ of the B-quad has $I$ 
as its associated interval  and the rank of $\hv$ is $l$.
If no feasible solution exists, then $\hgain(I,l) = - \infty$.

The base of the recurrence are the leaf nodes, and 
this paragraph explains how we dead with them.
If $l = 0$ (the root is also a leaf), and $I$ contains
three or more mandatory, then we set  $\hgain(I,l) = - \infty$.
If $l=0$ and $I$ contains two mandatory timeslots,
then we go through all the jobs and check if they are
hemi-covered by this leaf, and set   $\hgain(I,l)$
as the sum of those jobs that are hemi-covered.
If $l=0$ and $I$ contains one mandatory timeslot,
then we go trough all the other timeslots of $I$ and
compute the gain of the hemi-covered jobs, 
keeping one timeslot (which then defines the B-quad) of maximum
such gain.
If $l=0$ and $I$ contains no mandatory timeslot,
then we go trough all the pairs of timeslots of $I$ and
compute the gain of the hemi-covered jobs, 
keeping one pair of timeslots
(which then defines the B-quad) of maximum such gain.

Now consider the case $l>0$. $I$ will be associated with
node $\hv$, who will have children $\hv_1, \hv_2, \hv_3, \hv_4$.
We can choose the intervals associated with these children,
subject to these intervals being consecutive, disjoint,
and have $I$ as their union. So we try all possibilities
of four intervals, $I_1,I_2,I_3,I_4$.
For all the jobs $j$ with $W_j \subseteq I$, and
$W_j \not \subseteq I_k$  for $k=1,2,3,4$, we compute if they
are hemi-covered, and if yes, we add their gain to
$\sum_{k=1}^4 \hgain(I_k,l-1)$. 
Then $\hgain(I,l)$ will be the biggest such sum, 
over all the choices of $I_1,I_2,I_3,I_4$.

This dynamic program has $O(\hT^2 \log K)$ states and
each requires $O(\hT^3)$ summations of length $O(n)$
to be computed,  for a total running time of $O(n \hT^5 \log K)$.

To use AHKT, let $\tK'$ be the
the smallest power of $4$ at least $K$.
We add $\alpha$ ``dummy" timeslots before timeslot $0$, where 
$\alpha  \in \{1, \ldots, \tK'\}$; our algorithm
will try all these values of $\alpha$. 
Then we add $\beta$ dummy timeslots 
after timeslot $T$ so that $K + \alpha + \beta$
is the smallest power of $4$ strictly greater than $\tK' + K$.
We translate these timeslots (by $\alpha$) so that
the AHKT instances starts at $0$.
Note that $T' = T + \alpha + \beta = O(nK)$.
All the dummy timeslots are mandatory for AHKT and
as we keep the same set of jobs 
(the release times and deadlines were also translated),
no job has a dummy timeslot in its window.
We solve exactly $AHKT(\alpha)$ as
 indicated above by dynamic programming.

To use BHKT, let $\tK$ be the
the smallest power of $4$ at least $K$.
We add $\alpha$ ``dummy" timeslots before timeslot $0$, where 
$\alpha  \in \{1, \ldots, 2 \tK\}$; our algorithm
will try all these values of $\alpha$. 
Then we add $\beta$ dummy timeslots 
after timeslot $T$ so that $K + \alpha + \beta$
is twice the smallest power of $4$ strictly greater than $\tK + K$.
We translate these timeslots (by $\alpha$) so that
the AHKT instances starts at $0$.
Note that $\hT = T + \alpha + \beta = O(nK)$.
All the dummy timeslots are mandatory for BHKT and
as we keep the same set of jobs 
(the release times and deadlines were also translated),
no job has a dummy timeslot in its window.
We solve exactly $BHKT(\alpha)$ as
 indicated above by dynamic programming.

After  we compute all these values, we keep the one
with maximum total gain of hemi-covered jobs.

\begin{lemma}
\label{l_good_hemi_exists}
One of the values of $\alpha$ from either the AHKT or BHKT
satisfies that the total gain of the hemi-covered jobs
is at least $(1/16) \opt$.
\end{lemma}
\begin{proof}
We use a two-dimensional
probabilistic argument (that can be traced to
Arora \cite{A98}).
We pad if needed the optimum set of timeslots so that
$|\OPT| = K$. 
From $\OPT$ and $\alpha$, we construct
an A-quad $A(\alpha)$ as follows:
We have exactly $\gamma = K+ \alpha + \beta$ open timeslots
$t_1, t_2, \ldots, t_{gamma}$ 
(here we included all the mandatory timeslots).  
Note that $\gamma$ is a power of $4$ and that $\beta > 0$.
Have as leafs of $A(\alpha)$ the intervals 
$[t_1, t_2-1], [t_2, t_3 -1], 
\ldots [t_{\gamma -1}, t_{\gamma} - 1], [t_{\gamma},t_{\gamma}]$. 
Each of these intervals contains exactly one open timeslot,
which will be associated with the leaf of the A-quad that
has the associated intervals. Then the tree $A(\alpha)$
is built in bottom-up fashion.

Similarly, 
from $\OPT$ and $\alpha$, we construct
a B-quad $B(\alpha)$, where the leafs are intervals of the type
$[t_{2i-1}, t_{2i+1} -1]$.

Assume that $\alpha$ is chosen uniformly at random
from the set $0, 1, \ldots, K'-1$ and also we chose
independently  and uniformly if we are to use an $A(\alpha)$ or
$B(\alpha)$. We claim that the probability that a job $j$
covered by $\OPT$ is hemi-covered is $1/16$. We delay the 
proof of this crucial claim to see that this claim indeed
gives us the lemma. 

From the claim, we  obtain that the expected gain of the
hemi-covered jobs from $\OPT$ is at least $(1/16) \opt$.
Then the best of these A-quads or B-quads achieves
a gain of hemi-covered jobs of at least $(1/16) \opt$.
The dynamic program for the $\alpha$ that achieves
the best gain above also achieves at gain of hemi-covered
jobs of at least $(1/16) \opt$.

We return to the proof of the crucial claim.
First, we assume that $|W_j \cap \OPT |  = 1$.
Assuming $j$ is covered by $\OPT$, we have $p_j = 1$.
Let $y$ be the timeslot of $\OPT$ that appears before $x$,
or be the last of the $\alpha$ dummy timeslots if $x$
is the first timeslot of $\OPT$.
Let $z$ be the timeslot of $\OPT$ that appears after $x$,
or be the first of the $\beta$ dummy timeslots if $x$
is the last timeslot of $\OPT$.
 With probability $1/2$ we select an B-quad, and 
conditional on this, with probability $1/2$, a leaf
$v$ will have the interval $[y,z)$ associated with it.
Since $W_j \subseteq [y,z)$, we have that $j$ is hemi-covered
with probability $1/4$.

Second, let us assume that job $j$ has 
$2 \leq |W_j \cap \OPT | \leq 3$.
Assuming $j$ is covered by $\OPT$, we have $p_j \leq 3$.
Let $x$ be the first time slot of $\OPT$ in $W_j$ and
$I_j = [x, x')$, where $x'$ is the timeslot of $\OPT$
that
follows $x$ from left-to-right ($x' \in \OPT \cap W_j$).
 With probability $1/2$ we select an A-quad, and then one
leaf $v$ will have the interval $I_j$ associated with it.
Let $v'$ be the parent of $v$ in the A-quad.
If $v$ is the second child of $v'$, then one can check that
$v'$ has $W_j \subseteq I(v')$   and thus
$j$ is hemi-covered by the A-quad.
The probability, over choices of $\alpha$, that $v$ is a
second child, is $1/4$, and thus with probability $(1/2)(1/4)$
job $j$ is hemi-covered.

From now on, $\delta := |W_j \cap \OPT| \geq 4$ 
($\delta$ depends on $j$) . 
Let $x_1, x_2, \ldots, x_{\delta} = W_j \cap \OPT$,
with $x_1 < x_2 < \cdots < x_{\delta}$.
Let $y$ be the timeslot of $\OPT$ that appears before $x_1$,
or be the last of the $\alpha$ dummy timeslots if $x_1$
is the first timeslot of $\OPT$.
Let $z$ be the timeslot of $\OPT$ that appears after $x_{\delta}$,
or be the first of the $\beta$ dummy timeslots if $x_{\delta}$
is the last timeslot of $\OPT$.
We have three cases depending on the value of 
 $(\delta \mod 3)$. 

In a first case, $\delta = 3 \mu$, for an integer $\mu$.
Let $l$ be such that
 $\mu \leq 2^l < 2 \mu$.
In the first subcase, $l$ is even, 
and we only use A-quads (which we get with 
probability $1/2$). So we have $\mu \leq 4^L < 2 \mu$ for
$L \geq 1$ (since $\delta > 3$)
We look at the ``good" event that a node $v$ of level $L+1$
is associated with interval $I(v)$ that 
contains $W_j$, while $v_2$, the second child of $v$, is 
associated with an interval contained in $W_j$.
If $j$ is covered by $\OPT$, then $j$ is hemi-covered by the A-quad
in the case of this good event.

Due to the random $\alpha$,
the probability that $I(v_2)$ starts at a particular $x \in \OPT$
is exactly $1/(4^{L+1})$.
We claim that for all $i = 1, 2, \ldots \mu$, if $I(v_2)$ stars
at $x_i$, then we have a good event.
Indeed, for all these values of $i$, 
$I(v_2)$ ends before $x_{3 \mu}$ (since $4^L < 2 \mu$),
$I(v)$ starts at $y$ or before (since $4^L \geq \mu$),
and $I(v)$ ends  right before $z$ or later  (since $4^L \geq \mu$).
Thus the probability of a good event is at least 
$\mu \cdot (1/4^{L+1}) \geq (4^L/2) (1/4^{L+1}) = 1/8$.
Combined with the probability of choosing an A-quad,
we obtain that with probability at least $(1/16)$, $j$ is 
hemi-covered if it is covered by $\OPT$.

In the subcase that $l$ is odd, we only B-quads
(which we get with 
probability $1/2$).
 So we have $\mu \leq 2 \cdot 4^L < 2 \mu$ for
$L \geq 0$ (since $\delta > 3$).
Due to the random $\alpha$,
the probability that $I(v_2)$ starts at a particular $x \in \OPT$
is exactly $1/(2 \cdot 4^{L+1})$.
The rest of the argument is
the same, with $2 \cdot 4^L$ replacing $4^L$ above.

In the second case, $\delta = 3 \mu + 1$. 
Let $l$ be such that
 $ (1 + \mu) \leq 2^l < 2 (1 +  \mu)$.
In the first subcase, $l$ is even, 
and we only use A-quads (which we get with 
probability $1/2$).
 So we have $(1 + \mu) \leq 4^L < 2 (1 + \mu)$
for $L \geq 1$ (since $\delta > 3$).
We look at the same good event as in the first case, first
subcase.
One can verify as above
that for all $i = 1, 2, \ldots \mu$, if $I(v_2)$ stars
at $x_i$, then we have a good event.
Thus the probability of a good event is at least 
$\mu \cdot (1/4^{L+1}) \geq (4^L/2) (1/4^{L+1}) = 1/8$,
where we used that, since $2(\mu + 1) > 4^L$ and $L \geq 1$ 
and $\mu$ is an integer, then $\mu \geq 4^L/2$.
In the second subcase of the second case, $l$ is odd,
and we only use B-quads (which we get with 
probability $1/2$).
 So we have $(1 + \mu) \leq 2 \cdot 4^L < 2 (1 + \mu)$ for
$L \geq 0$ (since $\delta > 3$).
Due to the random $\alpha$,
the probability that $I(v_2)$ starts at a particular $x \in \OPT$
is exactly $1/(2 \cdot 4^{L+1})$.
One can verify as above
that for all $i = 1, 2, \ldots \mu$, if $I(v_2)$ stars
at $x_i$, then we have a good event. 
Thus the probability of a good event is at least 
$\mu \cdot (1/ (2 \cdot 4^{L+1}) ) \geq (4^L) (1/(2 \cdot 4^{L+1})) = 1/8$,
where we used that, since $2(\mu + 1) > 2 \cdot 4^L$
 and $L \geq 0$ 
and $\mu$ is an integer, then $\mu \geq 4^L$.

In the third case, $\delta = 3 \mu + 2$.  Turns out that
all the arguments of the second case work through.
\end{proof}

To proceed to the next stage, we take as $Z$ the original
(non-dummy) timeslots associated with the A-quad or B-quad
given by the best $\alpha$ (in terms of gain of hemi-covered jobs)
of all the AHKT and BHKT solutions,
and as $Y$ the set of hemi-covered jobs.

\subsection{Expanding the solution}
\label{ss_expand}

We start this stage with $(Y,Z)$ as produced by the first stage:
	for each  job $j \in Y$, at least $p(j)/3$ timeslots of 
	$Z$ are in $W_j$ (the window of $j$). Also $|Z| \leq K$.

Our {\bf expand} algorithm
(inspired by Algorithm 1 of \cite{calinescu2018energy})
 starts with $\hZ = Z$ and the ``ignites" in arbitrary
order the timeslots of $Z$ (we could start with the maximal
intervals of $Z$ and ignite them, but it would complicate
the notation and not improve the worst-case running time analysis).
Igniting a timeslot $q$ means finding the two timeslots before $q$
and the two timeslots after $q$ that are closest to $q$ but not in
$\hZ$, and add them to $\hZ$. This could make $\hZ$ grow beyond
the $[0,T]$ interval; the algorithm
would truncate it at the end in that case, but for simplicity
of argument we do not truncate $\hZ$ below.

Note that each timeslot of $Z$ creates exactly four new timeslots
and thus $|\hZ| = 5 |Z|$. It remains to show that each job of $A$
can be scheduled in the timeslots of $\hZ$.

Take an arbitrary job $j \in Y$. If $W_j \subset \hZ$, we are done.
Otherwise, there is are several maximal intervals 
$I_1, I_2, \ldots, I_q$ in $W_j \cap \hZ$.  
Take $b_i = |Z \cap I_i|$.
For $i = 1, \ldots,  q-1$,
due to the expanding process, there are at least
$2b_i$  timeslots in 
$I_i$ that are not in $Z$: these are the timeslots added 
to the right after
the igniting the timeslots of $Z \cap I_i$.
These added timeslots are in $W_j$
indeed since $I_i$ is followed in $W_j$
by a timeslot not in $I_i$.
If $q>1$, there are at least $2 b_q$ timeslots in
$I_q$ that are not in $Z$: these are the timeslots added
to the left after
the igniting the timeslots of $Z \cap I_q$.
These added timeslots are in $W_j$
indeed since $I_q$ is preceded in $W_j$
by a timeslot not in $I_q$.
If $q=1$, then, since there are timeslots in $W_j \setminus \hZ$,
we can apply one of the two cases above to find $3b_1$
timeslots in $W_j \cap \hZ$.
As a result $|\hZ \cap W_j| \geq 3 |Z \cap W_j|$, and therefore
$|\hZ \cap W_j| \geq p_j$.

\subsection{Sliding Window}
\label{ss_sliding}

We have that $|\hZ| \leq 5K$ and all the jobs of $Y$ 
can be scheduled in the timeslots of $\hZ$.
We compute, for each $q \in  \{1, 2, \ldots, |\hZ| \}$, the set
$Y_q$ of jobs that fit in the $K$ timeslots $Z_q$,
where $Z_q$ is defined as follows: if $q \leq |\hZ| - K + 1$,
then $Z_q$ consists of the timeslots $q, q+1, \ldots, q + K -1$
of $\hZ$ (taken from left to right).
If $q >  |\hZ| - K + 1$, then $Z_q$ consist of timeslots
$1, 2, \ldots, K - (|\hZ| - q + 1)$
 and the timeslots $q, q+1, \ldots, |\hZ|$.
Select as $Y'$ the $Y_q$ with the largest gain, and 
as $Z'$ the corresponding $Z_q$.
That $g(Y')  \geq (1/10) g(Y)$ follows from the next paragraph.

A probabilistic argument shows that choosing $q$ uniformly at
random yields $E[g(Y_q)]  \geq (1/10) g(Y)$. 
Indeed, for any job $j \in Y$, let $x_j$ be such that
$j$ can be scheduled in timeslots
$x_j, x_j + 1, \ldots, x_j + p_j -1$ of $\hZ$.
If $x_j \geq K - p_j +1$, then any
 $q \in \{x_j + p_j - K, \ldots, x_j\}$ would have $j \in Y_q$.
If $x_j < K - p_j + 1$, then any
 $q \in \{1, \ldots, x_j\} \cup
 \{|\hZ| + p_j + x_j -K, \ldots, |\hZ|\}$
 would have $j \in Y_q$.
In both cases, the set of $q's$ with $j \in Y_q$ has size at least
$K-p_j + 1$, and since $p_j \leq (K/2)$, this set of $q's$
has size at least $(1/10) 5K \geq (1/10) |\hZ|$.
Thus the probability that $j \in Y_q$ is at least $(1/10)$.

\section{Conclusions}
\label{s_conc}

We studied two variant of maximizing throughput subject to
a span budget constraint. 
The non-preemptive version is NP-hard and admits a FPTAS.
The preemptive version is APX-hard and admits
a constant-ratio  approximation algorithm.

One way to improve the constant may be to allow many more types of
quad-trees (instead of A-quads and B-quads), and increase the degree
of the nodes. Moreover, as in \cite{GR16}, one does not
have to rely only
on the second child of a node when defining hemi-cover,
but instead use all the children except the first and the last.

One clear further direction of research is to put capacity
on the machines, and then maximize throughput subject
to a hard constraint on the total busy time.

{\bf Acknowledgments:} 
ChatGPT was used for verifying the results of Section \ref{s_nonp},
resulting in many minor corrections.

\bibliographystyle{plain}
\bibliography{all}

\appendix

\section{APX-hardness of the preemptive variant}
\label{s_apx}

\begin{theorem}
    Weighted throughput active-time scheduling on general intervals is APX-hard.  This hold even when the timeline is linear in $n$
and all the gains are 1.
\end{theorem}
\begin{proof}
We follow \cite{AvH26}, by making the reduction from
Maximum Directed Cut on Acyclic Digraphs. 
The cardinality maximum directed cut (\textsc{MaxDiCut}) on DAGs (directed acyclic graphs) was proven to be NP-hard and APX-hard by Lampis et al. \cite{LKM11}.
Here is the cardinality \textsc{MaxDiCut} problem on DAGs:
Given is a directed acyclic graph \(G=(V,E)\) with vertex set 
\(V=\{1,\dots,n\}\) (topologically ordered)
 and directed arc set \(E\),
the objective is to find 
a set \(S\subseteq V\) that maximizes the number of
arcs that go from \(S\) to \(V\setminus S\). Let $\opt(G)$
denote the value of this maximum dicut.
Before making the reduction, we eliminate isolated vertices
so that the number of edges in $G$ is at least $V(G)/2$.

For each \(i\in V\), let \(a_i = 2i-1\) and \(b_i=2i\) be two adjacent time slots.
The active-time budget is \(K=|V|\). For each edge $v_iv_j \in E$
we introduce three jobs: $[a_1, a_i)$ has processing time 
$i-1$, $[b_i,a_j)$ has processing time $j-i+1$, and
$[b_j,b_{|V|})$ has processing time  $|V|-j$. 
If a job created as above has processing time $0$, we mean that it 
always brings gain, and we replace this job by a job with window
the whole timeline and processing time 1.
All the jobs have gain 1, and there can be multiple identical jobs.

Now we observe that if there is a dicut in $G$ with $c$ edges,
there is a solution for the scheduling instance with throughput
$2|E| + c$ (this part is borrows heavily from \cite{AvH26}).
Indeed, activate time slot \(a_i\) when \(i\notin S\), and choose
 \(b_i\) when \(i\in S\).

Note that the maximum dicut is at least $|E|/4$ 
(from the probabilistic argument where a vertex is put in $S$
with probability $1/2$), and therefore
 $2|E| + c \leq 9 \opt(G)$,

Now let $X$ be a set of $|V|$ open timeslots, with a throughput
of $\gamma$. We will obtain a dicut in $G$ with $\gamma - 2|E|$
edges, and this finishes the APX reduction.
Put vertex $v_i$ is $S$ if the number of timeslots open in
$[a_1,a_i)$ is at most $i-1$;
otherwise put $v_i$ in $V \setminus S$.
Note that the three jobs created from a directed
edge $v_iv_j$ have
disjoint intervals, and total processing time of $|V|$.
The only way to get all three jobs executed is if 
{\em exactly} $i-1$ timeslots are open in the interval $[a_1,a_i)$,
{\em exactly} $j - 1 + 1$ timeslots are open in the interval 
$[b_i,a_j)$
and {\em exactly}
 $n-j$ timeslots are open in the interval $[b_j,b_n)$.
If this happens, then $v_i$ is put in $S$ and $v_j$ not
(since, with $n-j$ timeslots open in  $[b_j,b_n)$,
there will be $j$ timeslots open in $[a_1,a_j)$),
and thus we get a directed edge crossing the dicut.
Thus for every occurrence of more than two jobs created
from the same directed edge being executed we get 
that that edge crosses the dicut.
\end{proof}

\end{document}